\documentclass[conference]{IEEEtran}
\IEEEoverridecommandlockouts

\usepackage{cite}
\usepackage{amsmath,amssymb,amsfonts}
\usepackage{algorithm}
\usepackage[noend]{algpseudocode}
\usepackage{graphicx}
\usepackage{textcomp}
\usepackage{xcolor}
\usepackage{booktabs}
\usepackage{multirow}
\usepackage{makecell}
\def\BibTeX{{\rm B\kern-.05em{\sc i\kern-.025em b}\kern-.08em
    T\kern-.1667em\lower.7ex\hbox{E}\kern-.125emX}}
\algrenewcommand\algorithmicrequire{\textbf{Input:}}
\algrenewcommand\algorithmicensure{\textbf{Output:}}
\algrenewcommand\alglinenumber[1]{\scriptsize #1:}
\begin{document}

\bstctlcite{IEEEexample:BSTcontrol}

\title{TRIM: Targeted Refinement of In-Service Mappings\\for Neuromorphic Processors}

\author{\IEEEauthorblockN{Xinyi Wang\textsuperscript{1},
Kaiyuan Yang\textsuperscript{2},
Sichen Liu\textsuperscript{1},
Haotian Liu\textsuperscript{1},
Chunyi Song\textsuperscript{3},\\
Charith Abhayaratne\textsuperscript{1},
John Goodenough\textsuperscript{1} and
Tiantai Deng\textsuperscript{1,*}}
\IEEEauthorblockA{\textsuperscript{1}\textit{School of Electrical and Electronic Engineering, The University of Sheffield, UK}\quad
\textsuperscript{2}\textit{The University of Edinburgh, UK}\\
\textsuperscript{3}\textit{Zhejiang University, China}\\
\textsuperscript{*}Corresponding author: t.deng@sheffield.ac.uk}}

\maketitle

\begin{abstract}
Neuromorphic processors run spiking neural networks (SNNs) on many cores, where neuron-to-core mapping determines peak spike-processing loads and link traffic, constraining per-step execution time. These bottlenecks vary with input activity, but high-quality static remapping is costly at runtime. We propose TRIM to refine deployed mappings after each observation window through selective adjacent-core neuron migration, using exact incremental evaluation with destination-core reuse. Across four SNNs with 6.5k--240k neurons, medium-strength TRIM-C and TRIM-L reduce peak core and link loads by 30.4\% and 14.8\% on average, respectively, versus fixed mappings, moving 0.7--2.6\% of neurons. On a 30-segment dynamic vision sensor (DVS) Gesture replay, TRIM-C reduces simulated execution time by 35.4\% and TRIM-L reduces network drain cycles by 11.3\%, including solve time and assuming zero hardware migration latency.
\end{abstract}

\section{Introduction}
\label{sec:intro}

Energy and throughput are major obstacles to deploying intelligence on edge
devices~\cite{Roy2019}. Spiking neural networks (SNNs) are event-driven, as a neuron computes only when it receives or emits a spike~\cite{Roy2019}.
Neuromorphic processors such as
TrueNorth, Loihi, and SpiNNaker distribute an SNN over many neurosynaptic cores
that exchange spikes as packets over a network-on-chip
(NoC)~\cite{Akopyan2015,Davies2018,Furber2014}.

Deploying an SNN requires mapping each neuron to a
core~\cite{Balaji2020,Ronzani2026}, which determines the processing load of
every core and the traffic on every link. Loihi and TrueNorth send one packet
to each destination core, where the spike is distributed to the receiving
neurons (destination-core reuse)~\cite{Davies2018,Akopyan2015}. A spike thus generates as many packets as there are cores hosting its
receivers~\cite{Ronzani2026}. As the cores synchronise at every time step, the
step time is set by the slower of the busiest core and the most heavily loaded
link. Placement alone therefore changes the step
time~\cite{Timcheck2026,Boyle2025}, and the bottleneck may shift between
computation and communication~\cite{Yik2025}. For this reason, a mapping should be
judged by its peak core load $C_{\max}$ and peak link load $L_{\max}$.

\begin{figure}[t]
\centering
\includegraphics[width=\columnwidth]{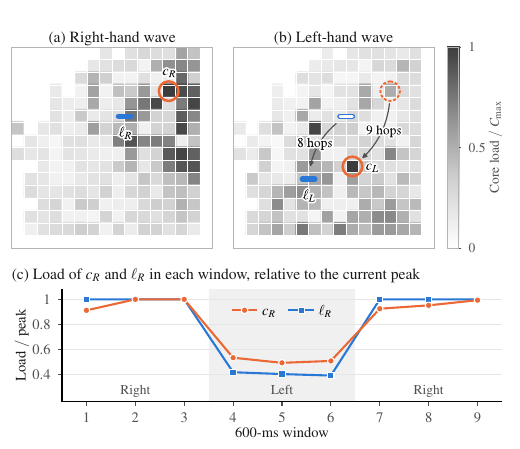}
\caption{The bottleneck of a fixed static mapping moves with the input
(AxonFlow mapping of DECOLLE, DVS Gesture user~29). (a)(b)~Core loads
normalised to $C_{\max}$ of each input; ring and bar: busiest core and link;
dashed ring and hollow bar in (b): their positions in (a). (c)~Per-window load of $c_R$ and
$\ell_R$, the busiest core and link of (a), relative to the current peak.}
\label{fig:motivation}
\end{figure}

Static mappings are computed before deployment from measured
activity~\cite{Balaji2020,Ronzani2026}, yet SNN activity, and with it the
bottleneck, varies with the input. On the same static mapping from AxonFlow~\cite{Ronzani2026}, replacing a
right-hand wave with a left-hand wave of the same user in DVS Gesture~\cite{Amir2017}, a dataset recorded by a
dynamic vision sensor (DVS), moves the busiest core by nine hops and the busiest link by
eight hops, as Fig.~\ref{fig:motivation}(a)(b) shows. In Fig.~\ref{fig:motivation}(c), the former busiest core and link drop to 51\% and 40\% of the new peaks. Within
an input, by contrast, the load distribution is largely stable. The core loads
of a \mbox{600-ms} window and the following 1.2\,s differ by only 2--5\% in total
variation, against 29\% between the two gestures. The mapping should therefore
be corrected at run time with the most recently observed activity.

Such run-time correction must meet four requirements. It should
(i) follow the latest activity, (ii) solve quickly and move few neurons,
(iii) preserve the quality of the deployed mapping, and (iv) explicitly exploit
destination-core reuse. Existing methods address related but different problems, and each meets
only some of these requirements. Static mappers optimise the mapping before
deployment and produce high-quality
mappings~\cite{Balaji2020,Xiao2022,Xiao2024,Ronzani2026,Ronzani2026b,Khorasanian2026},
but regenerating such a mapping is too costly to follow the latest
activity~\cite{Xiao2024,Ronzani2026b}. Run-time mappers such as
HCO~\cite{Balaji2020b} and MSPF~\cite{Xiao2022b} remap the network after online
learning or input changes to reduce spike communication. They re-partition the
network instead of refining the deployed mapping, and they do not bound how
many neurons move or how far. As Section~\ref{sec:across} shows, HCO thus moves
78--96\% of the neurons. Destination-core reuse is modelled explicitly
only by the offline hypergraph-based
mappers~\cite{Ronzani2026,Ronzani2026b,Khorasanian2026}.
MigSpike~\cite{Dang2022} reduces migration cost when remapping neurons for
fault recovery, so its remapping is triggered by faults rather than by load
bottlenecks.
To our knowledge, no existing method meets all four requirements while
addressing both core and link bottlenecks.

\begin{figure*}[t]
\centering
\includegraphics[width=\textwidth]{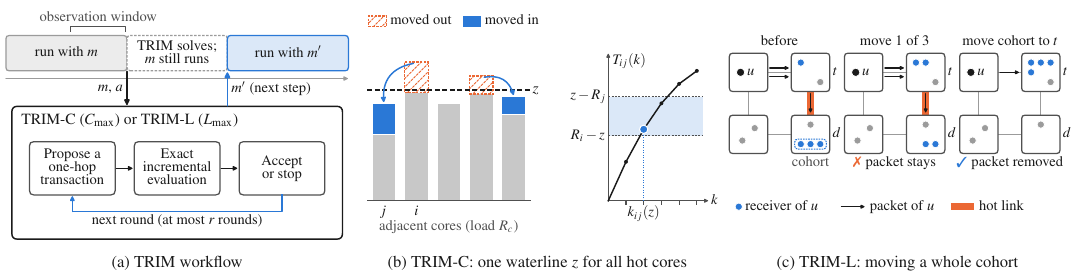}
\caption{Overview of TRIM. (a)~Workflow: after each observation window, TRIM
runs at most $r$ rounds of exactly evaluated one-hop transactions, and the
original mapping keeps running until the refined one takes effect. (b)~\mbox{TRIM-C} brings every core above a waterline $z$ below it,
and the transfer curve $T_{ij}(k)$ gives the number of steps required.
(c)~Moving part of a cohort leaves the packet in place, whereas moving the
whole cohort removes it from the hot link.}
\label{fig:overview}
\end{figure*}

To address this gap, we propose Targeted Refinement of
In-Service Mappings (TRIM), which meets the four requirements in turn. Its two operators,
\mbox{TRIM-Core} (\mbox{TRIM-C}) and \mbox{TRIM-Link} (\mbox{TRIM-L}), target the peak core
load and the peak link load, respectively. At the
end of each observation window, TRIM repairs the current bottleneck using the
activity of that window, as outlined in Fig.~\ref{fig:overview}. Each TRIM round moves only a few neurons near the
bottleneck to adjacent cores, accounts for the migration cost~\cite{Dang2022},
and recomputes only the affected packets. As a result, a TRIM call is
30--10{,}800$\times$ faster than regenerating the static mapping. Starting from the deployed mapping, TRIM
also preserves the result of offline optimisation, which, as
Section~\ref{sec:static} shows, refinement cannot recover. Finally, a source's packet to a core disappears
only when all its receivers on that core leave. \mbox{TRIM-L} therefore moves these
receivers as a group, and the incremental
evaluation counts packets exactly on this basis.

The main contributions are summarised as follows:
\begin{enumerate}
\item We show that the core and link bottlenecks of a fixed static mapping
move with the input but remain largely stable within an input.
\item We propose TRIM, a targeted refinement that accounts for migration cost.
\mbox{TRIM-C} lowers the peak core load with a waterline, and \mbox{TRIM-L}
lowers the peak link load by moving receivers in groups. Both share an exact
incremental evaluation built on destination-core reuse.
\item With all run-time costs included, the more effective operator shortens
the simulated time of four published SNN applications by 9.6--25.5\%.
\end{enumerate}

\section{TRIM: Targeted Refinement of In-Service Mappings}
\label{sec:method}

\subsection{System Model and Problem Definition}
\label{sec:model}

\subsubsection{Execution Model}
An SNN is a directed graph $G=(V,E)$ with $N=|V|$, deployed on an $s\times s$
two-dimensional mesh whose cores hold at most $K$ neurons each. A mapping $m$
assigns neurons to cores, $m^{-1}(c)$ is the set of neurons on core $c$, and a
snapshot $a$ records the spikes fired by each neuron in a window. Under
destination-core reuse~\cite{Davies2018,Ronzani2026}, with $\mathcal{T}_u$ the
target set of a source neuron $u$, the number of packets from core $i$ to core
$j$ is
\begin{equation}
F_{ij}=\sum_{u:\,m(u)=i} a_u\cdot
\mathbf{1}\!\left[\mathcal{T}_u\cap m^{-1}(j)\neq\emptyset\right].
\label{eq:packets}
\end{equation}

\subsubsection{Core Load and Link Load}
Following the Loihi configuration of \mbox{SANA-FE}~\cite{Boyle2025}, the receive
work and send work of core $c$ and the peak core load are
\begin{equation}
\begin{gathered}
R_c=\alpha\sum_i F_{ic}+\beta\!\!\sum_{v\in m^{-1}(c)}\!\! h_v,\qquad
S_c=\gamma\sum_j F_{cj},\\
C_{\max}=\max_c\,\max(R_c,\,S_c),
\end{gathered}
\label{eq:core}
\end{equation}
where $h_v$ is the number of synaptic events received by neuron $v$, and
$\alpha$, $\beta$, and $\gamma$ (16, 3.8, and 5.1\,ns) are the times to
receive a packet, process a synaptic event, and send a packet. Inter-core
packets follow XY routing. Since the NoC of Loihi supports only
unicast~\cite{Davies2018}, packets to different cores are counted separately
even on a shared link. With $\mathcal{R}(i,j)$ the set of links from core $i$
to core $j$, the peak link load is
\begin{equation}
L_{\max}=\max_{\ell}\ \sum_{i\neq j}F_{ij}\cdot
\mathbf{1}\!\left[\ell\in\mathcal{R}(i,j)\right].
\label{eq:link}
\end{equation}
We also record the number of inter-core packets $P$ and the packet-weighted
hop count $H$ to measure the communication side effects of migration.

\subsubsection{Migration Cost}
As in MigSpike~\cite{Dang2022}, we define
\begin{equation}
M_{\text{cost}}=\sum_{i,j} d_{ij}\cdot n_{ij},
\label{eq:mcost}
\end{equation}
where $n_{ij}$ is the number of neurons moved from core $i$ to core $j$, and
$d_{ij}$ is the hop distance between the two cores.

\subsubsection{Problem Definition}
Given $G$, $m$, $a$, $K$, and a target bottleneck
$X\in\{C_{\max},L_{\max}\}$, TRIM seeks a new mapping $m'$ that solves
\begin{equation}
\max_{m'}\ \ U_X=g_X-\lambda_X\,\mu-\Phi_X
\label{eq:utility}
\end{equation}
subject to two constraints. No core may hold more than $K$ neurons or become
empty, and in each round a neuron moves only to an adjacent core. Here, $g_X$ is the
percentage reduction of $X$, $\mu=100\cdot M_{\text{cost}}/N$ is the
migration ratio, $\lambda_X$ is the price of migration, and $\Phi_X$ penalises
growth of the other resource. As the full mapping problem is
NP-hard~\cite{Ronzani2026}, TRIM searches heuristically in the one-hop
neighbourhood of $m$.

\subsection{Two Properties and the TRIM Framework}
\label{sec:framework}

First, peaks must be
lowered as a whole. Since $C_{\max}$ and $L_{\max}$ are maxima, relieving only
the hottest core or link turns the next-hottest one into the new bottleneck, so
all cores or links near the peak must be addressed. Second, under
destination-core reuse, packets disappear only in whole groups. By
\eqref{eq:packets}, the packet from $u$ to core $d$ exists as long as $u$ has a
receiver on $d$. It disappears only when all these receivers, which we call a
\emph{cohort}, move together.

Algorithm~\ref{alg:trim} gives the procedure shared by both operators, with one
round in lines~3--5. In each round, an operator proposes a migration transaction
for the current bottleneck, i.e., a set of one-hop moves that take effect
together, and commits it after the exact incremental evaluation of
Section~\ref{sec:incremental}. The refinement depth
$r\in\{1,2,3\}$ (low, medium, and high strength) bounds the number of rounds,
and line~4 stops the search early if no transaction is acceptable.

\begin{algorithm}[t]
\caption{TRIM: refining an in-service mapping}
\label{alg:trim}
\footnotesize
\begin{algorithmic}[1]
\Require mapping $m$, snapshot $a$, capacity $K$, depth $r\in\{1,2,3\}$,
operator $O\in\{\text{TRIM-C},\text{TRIM-L}\}$
\Ensure refined mapping $m'$
\State $\sigma\gets\textsc{ExactState}(m,a)$ \Comment{Eqs.~\eqref{eq:packets}--\eqref{eq:link}}
\For{$t\gets 1$ \textbf{to} $r$}
  \State $D\gets O.\textsc{Round}(\sigma)$ \Comment{one-hop transaction or $\emptyset$}
  \State \textbf{if} $D=\emptyset$ \textbf{then break}
  \State $\sigma\gets\textsc{Apply}(\sigma,D)$ \Comment{exact incremental update}
\EndFor
\State \Return $\sigma.m$
\Statex
\Procedure{TRIM-C.Round}{$\sigma$}
  \State $Z\gets\textsc{PricedWaterlines}(\sigma)$ \Comment{by estimated $U_C$}
  \For{$z\in Z$}
    \State $D\gets\textsc{JointPlan}(\sigma,z)$ \Comment{all cores above $z$ go below}
    \State \textbf{if} $D\neq\emptyset$ \textbf{and} $\textsc{Accept}(\sigma,D)$
    \textbf{then return} $D$ \Comment{Eq.~\eqref{eq:accept}}
  \EndFor
  \State \Return $\emptyset$
\EndProcedure
\Statex
\Procedure{TRIM-L.Round}{$\sigma$}
  \State $Q\gets\textsc{SenderMoves}(\sigma)\cup\textsc{CohortMoves}(\sigma)$
  \State $\sigma'\gets\sigma$;\ \ $\mathcal{S}\gets\emptyset$;\ \ $\mathcal{S}^{\star}\gets\emptyset$
  \While{$Q$ contains an admissible transaction}
    \State $\delta\gets\textsc{BestAdmissible}(Q,\sigma')$ \Comment{Eqs.~\eqref{eq:utility}, \eqref{eq:penalty}}
    \State $\sigma'\gets\textsc{Apply}(\sigma',\delta)$;\ \ $\mathcal{S}\gets\mathcal{S}\cup\{\delta\}$;\ \ drop overlaps from $Q$
    \State \textbf{if} $U_L(\sigma,\mathcal{S})>U_L(\sigma,\mathcal{S}^{\star})$ \textbf{then} $\mathcal{S}^{\star}\gets\mathcal{S}$
  \EndWhile
  \State \Return $\mathcal{S}^{\star}$ \Comment{re-evaluated from $\sigma$ before commit}
\EndProcedure
\end{algorithmic}
\end{algorithm}

\subsection{TRIM-C: Lowering the Peak Core Load With a Waterline}
\label{sec:trimc}

To lower the peak as a whole, \mbox{TRIM-C} selects a target load $z$, called the
\emph{waterline}, and moves neurons so that every core loaded above $z$ falls
below it (Fig.~\ref{fig:overview}(b)). A lower waterline lowers the peak
further but requires more moves.

\subsubsection{Estimating the Number of Moves}
For a hot core $i$ and a less-loaded adjacent core $j$, \mbox{TRIM-C} moves the
neurons of $i$ to $j$ in descending order of $h$. Let $T_{ij}(k)$ be the
synaptic processing load transferred by the first $k$ steps. If $j$ is full,
each step also swaps back the neuron of $j$ with the smallest $h$, which counts
as an extra move. The fewest steps that bring $i$ down to $z$ without lifting $j$
above $z$ are
\begin{equation}
k_{ij}(z)=\min\{\,k:\ R_i-T_{ij}(k)\le z,\ \ R_j+T_{ij}(k)\le z\,\}.
\label{eq:steps}
\end{equation}
Each hot core uses the neighbour that requires the fewest moves, and summing
over all hot cores gives $M(z)$.

\subsubsection{Selecting the Waterline}
As the send work is unchanged in the estimate, a successful plan is expected to
lower $C_{\max}$ to $\max(z,\max_c S_c)$, which gives the estimated gain
$g_C(z)$. \mbox{TRIM-C} takes candidate waterlines from the core loads and from load
levels on $T_{ij}$ and tries those with a positive estimated utility
$U_C(z)=g_C(z)-\lambda_C\,\mu(z)$ in descending order of $U_C$, where
$\mu(z)=100\cdot M(z)/N$ and $\Phi_C=0$ (line~8). We set $\lambda_C=8$, i.e.,
every 1\% of neurons moved must lower the peak by at least 8 percentage
points.

\subsubsection{Joint Placement and Exact Acceptance}
As several hot cores may compete for the same cold core, \mbox{TRIM-C} gives each hot
core in turn the neighbour needing the fewest moves, starting with the
cores that have fewer available neighbours, and recomputes $T_{ij}(k)$ on the
updated loads each time (line~10). The plan is then evaluated exactly, with
hard constraints in place of $\Phi_C$:
\begin{equation}
g_C>0,\; U_C>0,\; \Delta_L\le 50,\; \Delta_H\le\min(15,\,5+2g_C),
\label{eq:accept}
\end{equation}
where $\Delta_L$ and $\Delta_H$ are the percentage increases of $L_{\max}$ and $H$
relative to the start of the round. The first plan that passes is committed
(line~11).

\subsection{TRIM-L: Lowering the Peak Link Load With Cohort Moves}
\label{sec:triml}

\mbox{TRIM-L} likewise lowers the peak as a whole. It treats every link within 1\% of
$L_{\max}$ as hot and builds candidates only for packets that traverse hot
links. Let $W$ be the total reduction needed to bring all hot links down to the
highest load among the other links. As reductions beyond $W$ rarely lower
$L_{\max}$ further, candidate sizes are set relative to $W$.

\subsubsection{Sender Moves}
Moving a source neuron changes the routes of all its packets. For each core
and each adjacent direction, \mbox{TRIM-L} ranks the sources by their estimated
reduction of hot-link traffic and takes several prefixes of this ranking as candidates,
including the shortest prefix whose estimated reduction covers $W$. Each core
keeps only the direction with the highest reduction per move.

\subsubsection{Cohort Moves}
Moving the whole cohort of $u$ on $d$ to an adjacent core $t$ removes the
packet from $u$ to $d$. If $u$ already has receivers on $t$, no new packet is
created either (Fig.~\ref{fig:overview}(c)). For each link at $L_{\max}$, \mbox{TRIM-L}
keeps the direction $d\to t$ that relieves it most and merges cohorts one at a
time in descending order of reduction per move, yielding one candidate per
merge until the estimated reduction covers $W$.
When the target core is full, both kinds of transaction swap back the neurons
with the least effect on hot links.

\subsubsection{Combination and Best Prefix}
Candidates interact, so \mbox{TRIM-L} combines them step by step. The utility $U_L$
follows \eqref{eq:utility} with $\lambda_L=1$ and the side-effect penalty
\begin{equation}
\Phi_L=w_P[\Delta_P]^{+}+w_H[\Delta_H]^{+},\; w_P=0.25,\; w_H=0.5,
\label{eq:penalty}
\end{equation}
where $\Delta_P$ and $\Delta_H$ are the percentage increases of $P$ and $H$, and
$[x]^{+}=\max(x,0)$. At each step, \mbox{TRIM-L} locks the admissible candidate that
does not raise $L_{\max}$ and increases $U_L$ the most (or, if none improves $U_L$,
the one that reduces the excess load the most) and removes the overlapping candidates
(lines~17--18). As intermediate steps may temporarily lower the utility, only
the cumulative prefix with the highest utility is committed (lines~19--20), as
in classical partitioning heuristics~\cite{Kernighan1970,Fiduccia1982}. All
parameters are fixed across experiments.

\subsection{Exact Incremental Evaluation}
\label{sec:incremental}

Because packets disappear only in whole cohorts, we keep a receiver count
$q_{p,c}$ for each connection pattern $p$ (sources with the same target set
share a pattern) and core $c$. Source $u$ sends a packet to core $c$ if and
only if $q_{p(u),c}>0$. A move changes only a few counts, and a packet appears
or disappears only when a count switches between zero and a positive value.
Evaluating a transaction thus updates only these packets and the link loads
along their XY routes, with a result identical to recomputing the entire
network. The routing table and connection patterns are built once at
initialisation, and a round of \mbox{TRIM-L} performs at most $A(A+1)/2$ exact
evaluations for $A$ initial candidates.

\section{Evaluation}
\label{sec:eval}

\subsection{Experimental Setup}
\label{sec:setup}

\subsubsection{Networks and Platform}
We evaluate TRIM on the platform model of Section~\ref{sec:model} with the
four SNNs in Table~\ref{tab:networks}, which have 6.5k to 240k neurons:
LeNet~\cite{LeCun1998} on MNIST~\cite{LeCun1998}, DECOLLE~\cite{Kaiser2020} on
DVS Gesture~\cite{Amir2017}, and ResNet20~\cite{He2016} and
VGG11~\cite{Simonyan2015} on CIFAR-10~\cite{Krizhevsky2009}. With a core
occupancy of 87--95\%, migration is tightly constrained by core capacity.
Static mappings are generated by AxonFlow~\cite{Ronzani2026}.

\begin{table}[t]
\caption{Networks and Platform}
\label{tab:networks}
\centering
\footnotesize
\setlength{\tabcolsep}{3pt}
\begin{tabular}{@{}lrrcrrr@{}}
\toprule
Network & Neurons & Conn. & Mesh & $K$ & Occ. & Gen.\ time\\
\midrule
LeNet~\cite{LeCun1998}     & 6{,}518   & 1.16\,M  & $8{\times}8$   & 108      & 94.3\% & 6.0\,s\\
DECOLLE~\cite{Kaiser2020}  & 57{,}344  & 133.3\,M & $16{\times}16$ & 256      & 87.5\% & 2{,}454\,s\\
ResNet20~\cite{He2016}     & 188{,}426 & 31.0\,M  & $14{\times}14$ & 1{,}024  & 93.9\% & 151\,s\\
VGG11~\cite{Simonyan2015}  & 239{,}626 & 141.0\,M & $16{\times}16$ & 986      & 94.9\% & 2{,}033\,s\\
\bottomrule
\end{tabular}\\[3pt]
\parbox{\columnwidth}{\scriptsize Conn.: logical connections, i.e., directed
connections after pooling and deduplication. Occ.: occupancy, neurons$/$(cores$\times K$). Gen.\
time: AxonFlow~\cite{Ronzani2026} wall-clock time, including adaptation and verification.}
\end{table}

\subsubsection{Inputs and Baselines}
In Section~\ref{sec:across}, each network uses two disjoint input batches, one
for observation and one for evaluation. LeNet uses 100 MNIST images per batch,
shifted right by four pixels to emulate a persistent shift of the target.
ResNet20 and VGG11 use 200 images per batch from five CIFAR-10 classes. For DVS
Gesture, the first 600\,ms of three clips from test users are observed and the
following 1{,}200\,ms are evaluated. We compare Fixed, the static mapping
itself, with Fresh, which TRIM refines with the activity just observed (the
online use). Stale, used only in Section~\ref{sec:static}, is refined at the
same time with pre-deployment calibration activity. We also compare with
HCO~\cite{Balaji2020b}, which re-partitions the network with the observed
activity to lower the largest spike traffic leaving a cluster. As HCO does not
specify how clusters are placed on cores, we place them so that the fewest
neurons move. Unless otherwise
stated, the strength is medium.

\subsubsection{Metrics and Simulation}
The target metrics $C_{\max}$ and $L_{\max}$ are mapping-level proxies,
computed per evaluation unit (an image or a clip), summed, and compared with
Fixed. Communication cost is measured by $H$, and migration cost by the
fraction of neurons moved and the mean migration distance. As the two
bottlenecks require models of different fidelity, Sections~\ref{sec:online}
and~\ref{sec:cases} measure the execution benefit with two simulators. For \mbox{TRIM-L},
BookSim2~\cite{Jiang2013} simulates routers cycle by cycle (XY routing, one
virtual channel, 8-flit buffers, \mbox{1-ns} cycle) and reports the time to
drain each \mbox{1-ms} step's packets from an empty network. For \mbox{TRIM-C},
\mbox{SANA-FE}~\cite{Boyle2025} reports the execution time from per-packet and
per-synaptic-event costs. Both sample time steps with
stratification.

\subsubsection{Timing}
The solve time is the wall-clock time of one TRIM call (single measurement),
excluding one-time initialisation. The online response time also includes data
preparation. All runs use an Intel Core Ultra~9 275HX, with single-threaded BLAS in Sections~\ref{sec:across}, \ref{sec:static}, and~\ref{sec:cases} and
24 threads in Section~\ref{sec:online}.

\subsection{Effect and Cost Across Networks}
\label{sec:across}

\subsubsection{Effect and Migration}
Table~\ref{tab:results} shows that each operator substantially lowers its target
bottleneck on all four networks while moving only 0.7--2.6\% of the neurons, by
1.00--1.03 hops on average. \mbox{TRIM-C} reduces $C_{\max}$ by 30.4\% on average
and by up to 53.3\% (VGG11), and \mbox{TRIM-L} reduces $L_{\max}$ by 14.8\% on
average and by up to 22.0\% (LeNet). A TRIM call (0.03--5.1\,s) is
30--10{,}800$\times$ faster than regenerating the static mapping of the same
network, whose generation time is listed in Table~\ref{tab:networks}.

\begin{table}[t]
\caption{Results Relative to Fixed (TRIM at Medium Strength)}
\label{tab:results}
\centering
\footnotesize
\setlength{\tabcolsep}{3.2pt}
\begin{tabular}{@{}llrrrrr@{}}
\toprule
Method & Network & \makecell{$C_{\max}$\\reduction} & \makecell{$L_{\max}$\\reduction}
& \makecell{$H$\\increase} & Moved & \makecell{Solve\\time}\\
\midrule
\multirow{4}{*}{\mbox{TRIM-C}} & LeNet    & \textbf{16.3\%} & $-$14.6\%  & 25.5\% & 1.8\% & 0.03\,s\\
                               & DVS      & \textbf{24.6\%} & $-$19.7\%  & 22.1\% & 1.9\% & 0.40\,s\\
                               & ResNet20 & \textbf{27.4\%} & $-$0.0\%   &  5.7\% & 1.5\% & 1.10\,s\\
                               & VGG11    & \textbf{53.3\%} & $-$120.0\% & 24.9\% & 1.4\% & 5.12\,s\\
\midrule
\multirow{4}{*}{\mbox{TRIM-L}} & LeNet    & 0.0\% & \textbf{22.0\%} & 3.4\% & 2.6\% & 0.03\,s\\
                               & DVS      & 0.0\% & \textbf{12.0\%} & 0.2\% & 0.7\% & 0.23\,s\\
                               & ResNet20 & 0.0\% & \textbf{7.7\%}  & 1.1\% & 1.0\% & 4.95\,s\\
                               & VGG11    & 0.0\% & \textbf{17.4\%} & 1.9\% & 0.7\% & 1.76\,s\\
\midrule
\multirow{4}{*}{HCO~\cite{Balaji2020b}} & LeNet    & $-$34.9\% & $-$66.0\%   & 196.9\%  & 85.4\% & 0.04\,s\\
                               & DVS      & 49.0\%    & $-$437.4\%  & 658.0\%  & 95.9\% & 0.29\,s\\
                               & ResNet20 & 6.3\%     & $-$605.9\%  & 797.2\%  & 89.5\% & 1.76\,s\\
                               & VGG11    & 14.9\%    & $-$1684.2\% & 3971.4\% & 78.0\% & 4.09\,s\\
\bottomrule
\end{tabular}\\[3pt]
\parbox{\columnwidth}{\scriptsize Bold: target of the operator. Negative
reductions are increases. $H$: packet-weighted hop count (total traffic).
Moved: fraction of neurons moved. DVS: DECOLLE on DVS Gesture.}
\end{table}

\subsubsection{Side Effects}
\mbox{TRIM-L} leaves $C_{\max}$ unchanged and raises the total traffic $H$ by at
most 3.4\%. \mbox{TRIM-C} raises $H$ by 6--26\% and $L_{\max}$ by up to 120\%
(VGG11), as a source whose receivers are spread to adjacent cores must send
packets to the new cores. Both increases are capped in each round by
\eqref{eq:accept}. The operator is therefore chosen at deployment for the
dominant bottleneck of the platform and the application, and
Sections~\ref{sec:online} and~\ref{sec:cases} evaluate the net effect of
\mbox{TRIM-C} with \mbox{SANA-FE}.

\subsubsection{Comparison With HCO}
HCO is comparably fast, but as it re-partitions the whole network, 78--96\% of
the neurons move at every update, even with the placement that moves the
fewest. Its $L_{\max}$ and total traffic $H$, a proxy for communication energy,
reach 1.7--18$\times$ and 3.0--41$\times$ those of Fixed, far above those of
TRIM. Its $C_{\max}$ reduction exceeds that of \mbox{TRIM-C}
only on DVS.

\subsubsection{Strength}
The benefit grows with strength, but with diminishing returns. On average, low
obtains 76\% of the benefit of high in 37\% of its solve time, and medium
obtains 92\% in 76\%. We therefore use medium by default, as it balances benefit
against solve time.
\subsection{Role of the Latest Activity and the Static Start}
\label{sec:static}

\begin{figure}[t]
\centering
\includegraphics[width=\columnwidth]{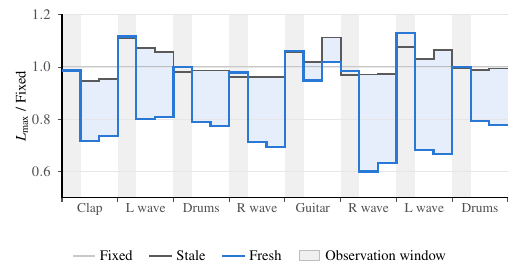}
\caption{Per-window $L_{\max}$ of \mbox{TRIM-L} (high, AxonFlow start) on the DVS
gesture sequence, relative to Fixed. Grey: observation windows, which run the
previous mapping. Light blue: Fresh below Stale.}
\label{fig:fresh}
\end{figure}
\subsubsection{Setup}
We concatenate eight \mbox{1.8-s} clips of five gesture classes from two test users
and run TRIM online at high strength. The first \mbox{600-ms} window of each
clip is observed before TRIM is called, and the new mapping takes effect from
the next window until the next update. Every call starts from the static
mapping refined once with calibration activity (the initial mapping), which
also runs in the first window. Since Fresh and Stale
differ only in their input, their difference stems solely from the latest
activity. The
static start is AxonFlow, a reproduction of SpiNeMap~\cite{Balaji2020}
(particle swarm optimisation with 16 particles and 40 iterations), or a random
placement with the same core-occupancy distribution.

\subsubsection{Role of the Latest Activity}
The benefit of TRIM comes from the latest activity. With \mbox{TRIM-L} from AxonFlow,
refining with calibration activity has almost no effect, and Stale remains close to Fixed in $L_{\max}$. In contrast, Fig.~\ref{fig:fresh} shows that Fresh is 17.5\% lower
than Stale. Fresh outperforms Stale in all six combinations of
start and operator, by up to 18.5\%.

This is because the bottleneck moves with the input. The hottest link changes
at every gesture switch but remains largely unchanged within a gesture.
Calibration activity is an average over many gestures and cannot locate the
hotspots of the current gesture. In 21 of 24 windows, Stale retains the hottest
link of Fixed, and on some gestures it even lies up to 11\% above Fixed. Fresh
instead refines for the hotspots just observed. Its
benefit persists over the later windows of the same gesture, whose activity was
not seen during refinement, and vanishes once the gesture changes. This produces
the sawtooth in Fig.~\ref{fig:fresh}. The benefit must therefore be regained
after every input change by repeated run-time refinement.

\subsubsection{Role of the Static Start}
Refinement cannot make up for the gap between static starts. Higher-quality
static mappings take longer to generate, namely 0.001\,s, 714\,s, and 2{,}454\,s
for random placement, SpiNeMap, and AxonFlow. The $L_{\max}$ of random placement
and SpiNeMap is 4.7$\times$ and 2.9$\times$ that of AxonFlow before refinement
and still 5.3$\times$ and 2.7$\times$ after it.
Random placement produces 22.6$\times$ the total traffic of AxonFlow
and more near-peak links, of which local moves can relieve only a few.

\subsection{Online Evaluation Including Solve and Migration Costs}
\label{sec:online}

\subsubsection{Setup}
We run TRIM online on a \mbox{236.9-s} controlled replay of 30 segments from
four test users excluded from calibration, with four types of synthetic
interference added after the original gestures. Each segment is observed for
600\,ms before TRIM is called. The current mapping keeps running during the solve (the solve wait),
execution then pauses for migration, and the new mapping runs until the next
update. As in Section~\ref{sec:static}, every solve starts from the initial
mapping. We assume an on-chip migration engine~\cite{Dang2022} that moves the
state, incoming synapses, and routing entries of the moved neurons over the
NoC. With a conservative 4\,B per synapse and the platform parameters of
Section~\ref{sec:setup}, the chip-wide migration throughput is about 3\,GB/s.

\subsubsection{Benefit With All Costs Included}
\begin{figure}[t]
\centering
\includegraphics[width=\columnwidth]{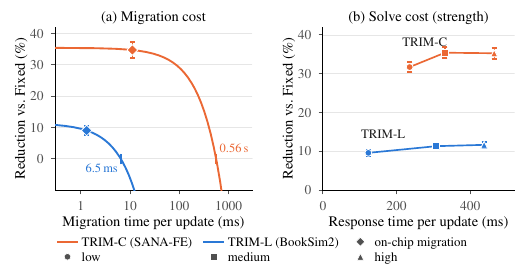}
\caption{Online evaluation with all run-time costs (\mbox{236.9-s} DVS replay,
relative to Fixed). (a)~Reduction at medium strength versus migration time per
update: curves from \eqref{eq:breakeven}, diamonds for the simulated on-chip
migration (approximate 95\% intervals), and ticks at zero reduction.
(b)~Reduction (solve wait included) and mean response time of the three
strength levels.}
\label{fig:online}
\end{figure}

With observation, solve wait, and migration included, continuous refinement
reduces the execution time in \mbox{SANA-FE} by 34.7\% (\mbox{TRIM-C},
1.53$\times$) and the drain time in BookSim2 by 9.0\% (\mbox{TRIM-L}).
Without migration, the reductions would be 35.4\% and 11.3\% (the left ends of
the curves in Fig.~\ref{fig:online}(a)), so migration costs only 0.7 and 2.3
percentage points.
Each update moves 3.2\% and 0.9\% of the neurons, by 1.02 and 1.01
hops on average, and transfers 32.9\,MB and 3.8\,MB in 11.1\,ms and 1.31\,ms,
whereas a segment lasts 7.9\,s on average.

\subsubsection{Robustness and Strength}
With all costs included, all 30 segments still show a positive reduction
(11--48\% for \mbox{TRIM-C} and 2--18\% for \mbox{TRIM-L}). Medium and high differ
by less than 0.4 percentage points, yet medium needs about 30\% less response
time. As Fig.~\ref{fig:online}(b) shows, low reduces it to 0.12--0.24\,s and keeps
85--90\% of medium's benefit.

\subsubsection{Break-Even Migration Time}
Each migration pauses execution for $t_m$, which is deducted from the benefit
in proportion to the execution time between two updates:
\begin{equation}
\rho=\rho_0-\frac{t_m}{b\,\tau},
\label{eq:breakeven}
\end{equation}
where $\rho_0$ is the reduction without migration, $b$ is the Fixed execution
time per second of input, and $\tau$ is the mean interval between updates. The curves in
Fig.~\ref{fig:online}(a) follow from \eqref{eq:breakeven}. With
$\tau=7.9$\,s, continuous refinement keeps a net benefit as long as the pause
per update stays below 0.56\,s (\mbox{TRIM-C}) and 6.5\,ms (\mbox{TRIM-L}).
These limits are 50$\times$ and 4.9$\times$ the simulated migration time.

\subsubsection{Comparison With Local Search}
We compare TRIM with a classical best-improvement local search under the same
initial mapping, activity, and migration budget. Each step exactly evaluates
all one-hop moves and swaps involving the current hotspots, with incremental
updates and merged equivalent moves, and applies the best one. On the first
segment, it needs 239\,s, though only 38 moved neurons, to reach the
$L_{\max}$ that \mbox{TRIM-L} attains in 0.43\,s with 164, and its $C_{\max}$
reduction stays at 14.5\% from 246\,s to the \mbox{300-s} limit, against
20.4\% for \mbox{TRIM-C} in 0.25\,s. A variant limited to 1--2\,s, which
accepts the best move of one hotspot neuron at a time, lowers $C_{\max}$ and
$L_{\max}$ over the 30 observation windows by 5.9--10.2\% and 8.1--13.9\%,
against 36.0\% and 30.0\% for TRIM in about 0.3\,s. All values are
mapping-level reductions on the observed activity, relative to the initial
mapping.

\subsection{Case Studies on Published SNN Applications}
\label{sec:cases}

\subsubsection{Setup}
Table~\ref{tab:cases} lists the four SNN applications, published by other
groups, to which we apply TRIM: gesture recognition from electromyography (EMG) and
event-camera input~\cite{Ceolini2020}, event-camera gesture recognition under
sensor noise with NoisyDECOLLE~\cite{Stadtmann2023}, odour recognition from
chemical sensors~\cite{Imam2020}, and speech enhancement with
Spiking-FullSubNet~\cite{Hao2025}. Two of
them~\cite{Ceolini2020,Imam2020} were deployed on Loihi by their authors. We
use the released code and models, calibrate the initial mapping on a
few inputs, and evaluate all remaining test inputs. Each input starts from the
initial mapping, and TRIM updates it once after the first 600\,ms without first
checking whether the bottleneck has moved, except for odour, whose update rule is
given in Table~\ref{tab:cases}.
Solve wait and migration are charged as in Section~\ref{sec:online}.

\begin{table}[t]
\caption{Published SNN Applications (Reduction vs.\ Fixed, \%)}
\label{tab:cases}
\centering
\footnotesize
\setlength{\tabcolsep}{3.5pt}
\begin{tabular}{@{}lrrrrrr@{}}
\toprule
 & & & \multicolumn{2}{c}{\mbox{TRIM-C}} & \multicolumn{2}{c}{\mbox{TRIM-L}}\\
\cmidrule(lr){4-5}\cmidrule(l){6-7}
Application & Neurons & Test inputs & Target & Time & Target & Time\\
\midrule
Gesture~\cite{Ceolini2020}     & 31.2k & 158 (5.3\,min) & 25.7 & \textbf{25.5} & 11.7 & 1.4\\
Noisy DVS~\cite{Stadtmann2023}   & 57.3k & 864 (98\,min)  & 24.2 & \textbf{23.9} & 4.6  & 1.6\\
Odour~\cite{Imam2020}        & 3.7k  & 100            & 1.1  & 0.7           & 22.8 & \textbf{19.4}\\
Speech~\cite{Hao2025}         & 6.1k  & 331 (2.8\,h)   & 9.1  & 6.2           & 26.1 & \textbf{9.6}\\
\bottomrule
\end{tabular}\\[3pt]
\parbox{\columnwidth}{\scriptsize Test inputs: count (total duration); Noisy DVS:
288 gestures $\times$ 3 conditions. Target: per-step peak core (\mbox{TRIM-C}) or
link (\mbox{TRIM-L}) load, summed over steps. Time: execution time in
\mbox{SANA-FE}~\cite{Boyle2025} (\mbox{TRIM-C}) or drain time in BookSim2~\cite{Jiang2013} (\mbox{TRIM-L}), with
solve wait and migration; bold: the larger. Strength: low; medium for
\mbox{TRIM-C} on Gesture and Noisy DVS. Gesture: one cross-validation fold. Odour: updated at
the first input of each odour if the target drops by ${\geq}5\%$; solve wait
not charged.}
\end{table}

\subsubsection{Results}
Table~\ref{tab:cases} shows that each application benefits substantially from one
operator, but the operator differs. \mbox{TRIM-C} shortens the execution time of the two
event-camera gesture applications by 25.5\% (1.34$\times$) and 23.9\%, whereas
\mbox{TRIM-L} reduces the drain time of odour recognition and speech
enhancement, which process chemical-sensor and audio input, by 19.4\% and
9.6\%. The time reductions are smaller than the target reductions, especially
for \mbox{TRIM-L}, as the simulated time also depends on contention and transfer
delay outside the target and includes migration. In these applications, the more effective operator follows
the input type, which may guide the choice of operator at deployment.

\section{Conclusion}
\label{sec:conclusion}

We have presented TRIM, a run-time refinement of deployed SNN mappings
that targets the core and link bottlenecks moving with the input. Moving only
0.7--2.6\% of the neurons to adjacent cores, \mbox{TRIM-C} and \mbox{TRIM-L}
reduce the peak core and link loads of four SNNs by 30.4\% and 14.8\% on
average, with each call 30--10{,}800$\times$ faster than regenerating a static
mapping. Refining with the latest activity yields bottlenecks up to 18.5\% lower
than refining with pre-deployment activity. With solve and migration time
included, TRIM shortens the simulated time of a gesture replay by 34.7\%
(\mbox{TRIM-C}) and 9.0\% (\mbox{TRIM-L}), and that of four published SNN
applications by 9.6--25.5\% with the more effective operator. As a new input does not always move
the bottleneck enough for an update to be worthwhile, we plan to add a monitor
that calls TRIM only when activity shifts significantly and
\eqref{eq:breakeven} predicts a net gain.

\clearpage
\bibliographystyle{IEEEtran}
\bibliography{refs}

\end{document}